\pdfoutput=1

\documentclass[11pt]{article}

\usepackage[]{ACL2023}

\usepackage{times}
\usepackage{latexsym}

\usepackage[T1]{fontenc}

\usepackage[utf8]{inputenc}

\usepackage{microtype}

\usepackage{inconsolata}

\usepackage{graphicx}
\usepackage{natbib}
\usepackage{amsmath,amsfonts}
\usepackage{multirow}
\usepackage{array}
\usepackage{tabularray}
\usepackage{stfloats}
\usepackage{todonotes}
\usepackage{algorithm}
\usepackage{algorithmic}
\usepackage{booktabs}
\usepackage{bbding}
\usepackage{subcaption}
\usepackage{mdframed} 
\usepackage{float}
\usepackage{hyperref}
\usepackage{color}
\usepackage{amssymb}
\usepackage{xcolor}

\title{Select Sentences, Not Reasoning Chains: Efficient Evidence Completion via Selective Feedback Retrieval}

\author{Hui Huang\thanks{Equal contribution.},
        Haotian Zhu\footnotemark[1], 
        Julien Velcin$^{1}$ \\
  $^{1}$École Centrale de Lyon, LIRIS CNRS UMR 5205, France \\
  \texttt{shds21@outlook.com}, 
  \texttt{zhtrichardbobo@gmail.com} \\
  \texttt{julien.velcin@ec-lyon.fr}}

\begin{document}
\maketitle
\begin{abstract}
In multi-document question answering, initial retrieval can return relevant documents while missing a critical bridging piece that has little overlap with the question.
Existing dense feedback methods refine queries for general relevance rather than missing evidence, whereas large language model (LLM) agents incur multi-second latency.
We propose \textbf{Lightweight Selective Feedback Retrieval (LSFR)}, a two-pass framework over a frozen encoder and index.
LSFR selects a few informative first-pass sentences, encodes them with the question, and applies a small query-vector adjustment for one supplemental search.
Across HotpotQA, 2WikiMultiHopQA, and MuSiQue on BGE and MPNet, LSFR raises evidence completeness by 7.4 to 25.1 points with BGE over one-pass retrieval and answer F1 by 1.2 to 4.0 points.
Under a two-pass budget, LSFR (BGE) matches or exceeds Search-R1 in completeness on two-hop benchmarks in under 42\,ms per query, running over $60\times$ faster than two-pass LLM agents and $8$ to $12\times$ faster than EfficientRAG.
We will publicly release our source code and evaluation scripts.
\end{abstract}

\section{Introduction}
\label{sec:introduction}

Multi-document question answering, like scientific synthesis \citep{asai2026synthesizing} and fact verification \citep{akhtar2025averitec}, requires retrieving a complete set of supporting documents \citep{yang2018hotpotqa,trivedi2022musique}.
However, a candidate set may contain numerous relevant documents yet still omit a critical bridging piece, leaving the overall evidence set incomplete.
Simply retrieving more documents with the unchanged question rarely fills that gap, as the missing document may share little direct overlap with the original question; instead, the entities or facts needed can appear in the initial retrieval results \citep{trivedi2023interleaving}.
These cross-document dependencies motivate a retrieval framework that leverages initial results to guide a second retrieval step and directly recover missing evidence.

\begin{figure}[t]
    \centering
    \includegraphics[width=\columnwidth]{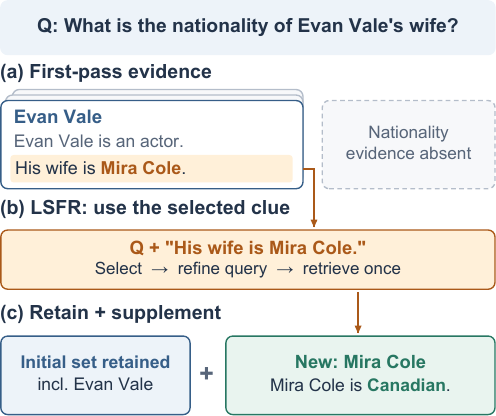}
    \caption{Illustrative example of Lightweight Selective Feedback Retrieval (LSFR).
    Given a question about the nationality of Evan Vale's wife, 
    (a) first-pass retrieval finds Evan Vale's document while missing his wife's.
    (b) LSFR selects the sentence identifying his wife (Mira Cole) as a feedback clue to refine the query for one supplemental retrieval.
    (c) LSFR then retains the initial set and supplements it with the newly retrieved documents containing the missing nationality evidence.}
    \label{fig:teaser}
\end{figure}

As illustrated in Figure~\ref{fig:teaser}, an incomplete initial candidate set often contains clues for locating missing documents \citep{khattab2021baleen}, yet retrieved texts also introduce irrelevant or redundant content that can degrade feedback retrieval \citep{li2022does}.
Effective feedback selection must therefore distinguish sentences that help recover absent evidence from those that are topically related.
Existing paradigms either optimize general relevance rather than missing evidence \citep[ANCE-PRF, CWPRF;][]{yu2021improving,wang2023effective}, require encoder retraining or token filtering that adds hundreds of milliseconds \citep[Baleen, EfficientRAG;][]{khattab2021baleen,zhuang2024efficientrag}, or rely on multi-second LLM reasoning \citep[IRCoT, Search-R1;][]{trivedi2023interleaving,jin2025searchr1}.
This leads to our central research question:

\smallskip
\noindent\textbf{RQ:} \emph{Can we supervise sentence-level feedback with offline missing-evidence recovery to complete multi-hop evidence in a single supplemental search over a frozen retriever and index?}
\smallskip

We introduce \textbf{Lightweight Selective Feedback Retrieval (LSFR)} to address this question.
LSFR selects a small set of original sentences from first-pass documents, jointly encodes them with the question, and calibrates the resulting query representation for one supplemental search.
Offline training labels record whether a question--sentence pair successfully retrieves a gold document omitted in the first pass, requiring only standard document-level evidence annotations.
At inference, LSFR retains the first-pass results and searches for additional documents outside the initial set, reusing the frozen encoder and document index.

We evaluate LSFR on HotpotQA \citep{yang2018hotpotqa}, 2WikiMultiHopQA \citep{ho2020constructing}, and MuSiQue \citep{trivedi2022musique}, measuring both evidence completeness and full-request latency.
Completeness is defined as the fraction of questions whose candidate sets contain a complete gold evidence set.
LSFR consistently improves completeness across both BGE and MPNet backbones, with BGE achieving gains of 7.4 to 25.1 points over its query-only baseline.
Across the three benchmarks, LSFR (BGE) achieves a favorable completeness--latency trade-off, matching or surpassing Search-R1 on HotpotQA and 2Wiki while running 8--12$\times$ faster than EfficientRAG and 62--327$\times$ faster than the LLM agents.

Our main contributions are summarized as follows:
\begin{itemize}
    \item We formulate feedback selection around missing-evidence recovery and propose LSFR, a lightweight pipeline that learns a distilled sentence selector and applies residual query calibration for a single supplemental search over a frozen encoder and index.
    \item Across three multi-hop benchmarks and two retrieval backbones, we demonstrate substantial gains in evidence completeness and downstream answer F1 at millisecond-scale latency, analyzing both component contributions and recovery across initial evidence states.
\end{itemize}

\section{Related Work}
\label{sec:related_work}

\subsection{Pseudo-Relevance Feedback and Query Adaptation}
\label{sec:related-prf}

Pseudo-relevance feedback (PRF) uses initially retrieved documents to refine the query \citep{lavrenko2001relevance}.
Dense PRF methods modify either the query input or its representation.
ANCE-PRF trains a query encoder to jointly encode the question and feedback passages while reusing the document index \citep{yu2021improving}.
ColBERT-PRF selects feedback embeddings for multi-vector query expansion \citep{wang2021pseudo}, while vector-based PRF combines query and document representations \citep{li2023pseudo}.
Their effectiveness also depends on feedback relevance \citep{li2022does}.
Learning offers an alternative to heuristic feedback rules:
CWPRF learns contrastive weights for expansion embeddings \citep{wang2023effective}, and Generalized PRF trains a natural-language query rewriter with retrieval-oriented reinforcement learning \citep{tu2025generalized}.

\subsection{Evidence Coverage and Supplemental Retrieval}
\label{sec:related-multidoc}

MDR conditions dense retrieval on previously retrieved passages \citep{xiong2021answering}, GRITHopper learns multi-hop dense retrieval without explicit decomposition \citep{erker2026grithopper}, IRCoT interleaves retrieval with generated reasoning \citep{trivedi2023interleaving}, and question decomposition issues LLM-generated sub-queries followed by reranking \citep{ammann2025question}.
To avoid costly generation, recent RAG systems use discriminative modules to route retrieval depth \citep[Adaptive-RAG;][]{jeong2024adaptiverag}, critique relevance and support \citep[Self-RAG;][]{asai2024selfrag}, or verify grounding \citep[MiniCheck;][]{tang2024minicheck}, while ParaSet scores subsets within a first-stage candidate pool \citep{song2026scoring}.
However, these routing, verification, and subset-selection modules govern retrieval control or filter already retrieved candidates rather than search the corpus for missing bridging evidence.
Closer to our goal, GRAIL targets missing-evidence retrieval and sequential pool construction in multimodal QA via context-vector subtraction \citep{o2026subtraction}, whereas LSFR completes text evidence in one supplemental search over a frozen dense index by selecting original bridging sentences, while remaining orthogonal to downstream reranking or verification.

\subsection{Learning to Select Retrieval Feedback}
\label{sec:related-selection}

Feedback selection determines which retrieved content guides subsequent retrieval.
Maximal Marginal Relevance (MMR) balances relevance and novelty \citep{carbonell1998use}, while BERT-QE selects text chunks for query expansion in document reranking \citep{zheng2020bert}.
Baleen extracts sentence-level facts for subsequent retrieval hops and uses remaining gold passages to supervise retrieval \citep{khattab2021baleen}.
EfficientRAG uses token labeling and filtering to construct multi-hop queries without per-hop LLM calls \citep{zhuang2024efficientrag}, while context compressors such as RECOMP select or summarize retrieved text for downstream reader performance rather than subsequent retrieval \citep{xu2024recomp}.
More recently, the Autoregressive Retriever (ARR) learns feedback-item selection through reinforcement learning, adapting the query side while keeping the item index fixed during this stage \citep{zhao2026autoregressive}.
Whereas Baleen, EfficientRAG, and ARR rely on encoder fine-tuning or multi-step online selection, LSFR selects original sentences for one supplemental search while keeping both the base encoder and document index frozen.
LSFR learns offline which sentences recover missing documents and how to adjust the query representation, which is key to fast inference.

\section{Method}
\label{sec:method}

\begin{figure*}[t]
    \centering
    \includegraphics[width=0.98\textwidth]{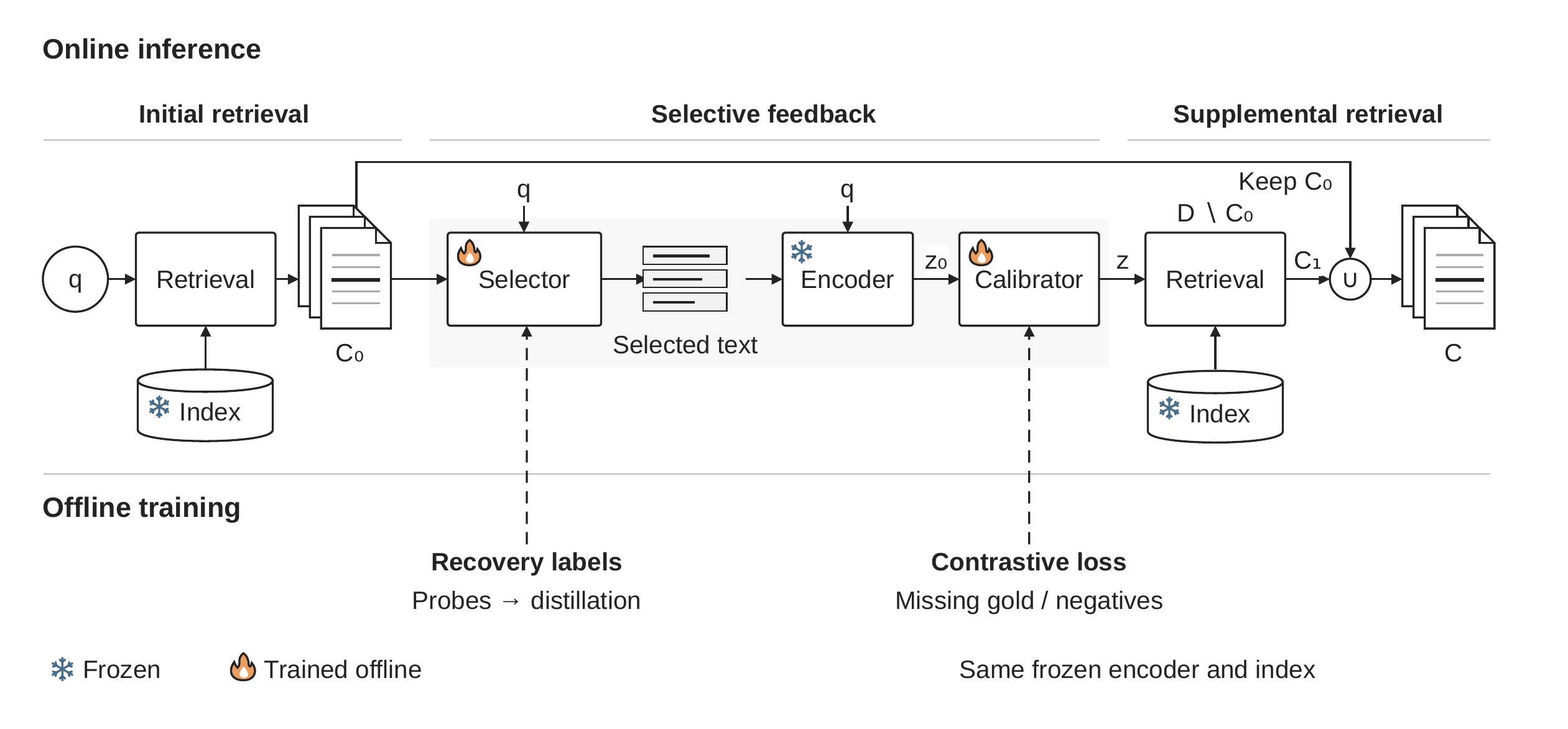}
    \caption{
        Overview of LSFR.
        Sentence selection and residual query calibration guide one supplemental retrieval outside $C_0$, yielding $C=C_0\cup C_1$.
        Dashed arrows indicate offline supervision.
        Snowflakes denote frozen components; flames denote modules trained offline.
        Both passes share the frozen retrieval encoder and index.
    }
    \label{fig:overview}
\end{figure*}

We introduce \textbf{Lightweight Selective Feedback Retrieval} (LSFR) to improve evidence completeness while limiting online cost.
Figure~\ref{fig:overview} summarizes LSFR.
A distilled selector first extracts feedback sentences from the initial candidate set, LSFR encodes them with the original question, and a residual calibrator turns the result into the feedback query for one supplemental retrieval.

\subsection{Retrieval Setup}
\label{sec:task-overview}

Let $q$ be a question and $\mathcal D$ a document corpus.
A frozen dense encoder $E$ maps $q$ to an $\ell_2$-normalized query vector $\mathbf q=E(q)$.
Each document $d\in\mathcal D$ consists of a title $t_d$ and an ordered sequence of sentences $\operatorname{Sent}(d)=(s_{d,1},\ldots,s_{d,|\operatorname{Sent}(d)|})$.
Offline, the same encoder $E$ maps each sentence $s\in\operatorname{Sent}(d)$ to a normalized embedding $\mathbf e_s=E(s)$, associating each document $d$ with its sentence-vector set $\{\mathbf e_s \mid s\in\operatorname{Sent}(d)\}$.

We score each document by its best-matching sentence, using maximum-inner-product aggregation as in multi-vector retrieval \citep{luan2021sparse}:

\begin{equation}
    \operatorname{score}(\mathbf q,d)
    =
    \max_{s\in\operatorname{Sent}(d)}
        \mathbf q^\top\mathbf e_s.
    \label{eq:document-score}
\end{equation}

For a query vector $\mathbf q$, let $\operatorname{Top}_k(\mathbf q;\mathcal D)$ return the top $k$ highest-scoring distinct documents under Equation~\ref{eq:document-score}.
First-pass retrieval returns the initial candidate set

\begin{equation}
    C_0 = \operatorname{Top}_{K_0}(E(q); \mathcal{D}),
    \label{eq:initial-retrieval}
\end{equation}
where $K_0$ is the number of initially retrieved documents.
LSFR retains $C_0$ and uses its text to construct a feedback query for retrieving $K_1$ additional documents from the remaining corpus.

\subsection{Feedback Selection for Evidence Completion}
\label{sec:sentence-selection}

While $C_0$ contains clues pointing to unretrieved gold documents, most sentences in $C_0$ merely repeat known facts or introduce off-topic noise.
To isolate useful clues at inference, a lightweight selector scores candidate sentences in $C_0$ by their estimated utility for recovering missing evidence outside $C_0$ (trained offline via retrieval probes; Section~\ref{sec:offline-training}) and retains the top-$L$ sentences.

\paragraph{Candidate sentences.}
To limit the amount of text scored online, we form the sentence pool from the top $K_{\mathrm{doc}}$ documents in $C_0$:

\begin{equation}
    \mathcal S_q
    =
    \bigcup_{d\in\operatorname{Top}_{K_{\mathrm{doc}}}(C_0)}
        \operatorname{Sent}(d).
    \label{eq:candidate-sentences}
\end{equation}
Each sentence retains its document identity and position in the original text for subsequent contextual scoring.

\paragraph{Contextual scoring.}
Since whether a sentence supplies a bridging clue depends on both the question and its local document context, the selector scores sentences within contextual windows rather than in isolation.
Following Baleen's sentence-marker design \citep{khattab2021baleen}, we divide each document $d$ into non-overlapping windows that preserve sentence order, prepending $q$, the document title $t_d$, and a special marker $[\mathrm{SENT}]$ before each sentence.
For a window of $m$ sentences, the selector input is

\begin{equation}
\begin{aligned}
    x={}&
    [\mathrm{CLS}]\,q\,[\mathrm{SEP}]\,t_d\,[\mathrm{SEP}]\\
    &[\mathrm{SENT}]\,s_1\cdots
      [\mathrm{SENT}]\,s_m\,[\mathrm{SEP}].
\end{aligned}
\label{eq:selector-input}
\end{equation}
where the first two $[\mathrm{SEP}]$ tokens delimit the question, title, and sentence block, and the final $[\mathrm{SEP}]$ marks the end of the sequence.
Let $\mathbf h_{p_j}$ be the output representation at the $[\mathrm{SENT}]$ marker preceding $s_j$.
A shared linear head computes its scalar score:

\begin{equation}
    a_j=\mathbf w^\top\mathbf h_{p_j}+b.
    \label{eq:sentence-score}
\end{equation}

Aggregating scores across all windows of $\mathcal S_q$, we select the $L$ highest-scoring sentences in descending score order to form the feedback sequence

\begin{equation}
    \widehat{\mathbf S}_q
    =
    (\hat s_1,\ldots,\hat s_L),
    \label{eq:selected-feedback}
\end{equation}
which limits the text length passed to supplemental query encoding in Section~\ref{sec:query-calibration}.

\subsection{Query Refinement and Supplemental Retrieval}
\label{sec:query-calibration}

Following dense PRF methods that refine query representations \citep{yu2021improving}, we concatenate the original question with the feedback sequence and encode the result into an initial feedback representation $\mathbf z_0$:

\begin{equation}
    \mathbf z_0
    =
    E\!\left(
        \operatorname{Concat}(q,\hat s_1,\ldots,\hat s_L)
    \right).
    \label{eq:initial-feedback-representation}
\end{equation}

Since the frozen encoder $E$ is trained for short-query matching rather than multi-sentence feedback inputs, $\mathbf z_0$ can remain biased toward already retrieved context or surface distractors.
Instead of fine-tuning a separate feedback query encoder \citep{yu2021improving,xiong2021answering}, we follow lightweight residual feature adaptation on frozen encoders \citep{houlsby2019parameter,gao2024clipadapter} and apply a small query-side module $F_\Delta$ directly to $\mathbf z_0$.
$F_\Delta$ retains $\mathbf z_0$ as the base representation and learns an additive shift guided by an offline contrastive objective (Section~\ref{sec:offline-training}).
The resulting feedback query is:

\begin{equation}
    \mathbf z
    =
    \operatorname{norm}\!\left(
        \mathbf z_0+\alpha F_\Delta(\mathbf z_0)
    \right).
    \label{eq:calibrated-query}
\end{equation}
where $\operatorname{norm}$ denotes $\ell_2$ normalization, $F_\Delta$ is a two-layer ReLU feed-forward network with an $\ell_2$-normalized output, and the learned scalar $\alpha$ (shared across questions) is initialized to zero so that training starts from $\mathbf z=\mathbf z_0$.

The feedback query $\mathbf z$ retrieves the supplemental set $C_1$ outside $C_0$, and the final candidate set $C$ is their union:

\begin{equation}
    C_1
    =
    \operatorname{Top}_{K_1}(\mathbf z;\mathcal D\setminus C_0),
    \qquad
    C=C_0\cup C_1.
    \label{eq:supplemental-retrieval}
\end{equation}

Excluding $C_0$ directs the second pass toward new documents, and the union keeps all of $C_0$.
Every question follows this two-pass procedure.
Inference requires neither gold evidence nor a test of evidence completeness.

\subsection{Offline Training}
\label{sec:offline-training}

Both the selector and the residual calibrator are trained offline in sequence while $E$ and the corpus index remain frozen.
Let $G_q$ denote the gold evidence set for a training question $q$; when annotations admit multiple valid gold sets, we choose the set maximizing $|G\cap C_0|/|G|$ and keep this choice fixed throughout training.
The gold evidence missed by first-pass retrieval is
\begin{equation}
    M_q=G_q\setminus C_0.
    \label{eq:missing-gold}
\end{equation}

\paragraph{Supervision for feedback selection.}
Since standard multi-hop datasets provide only document-level gold sets $G_q$ rather than sentence-level feedback annotations, we construct binary sentence labels offline via one-step retrieval probes to supervise the selector.
For each training question with $M_q\ne\varnothing$ and each candidate sentence $s\in\mathcal S_q$, a probe combines $s$ with $q$, encodes the input with the frozen encoder $E$, and retrieves $K_1$ documents outside $C_0$:
\begin{equation}
    C_{q,s}
    =
    \operatorname{Top}_{K_1}\!\left(
        E\!\left(\operatorname{Concat}(q,s)\right);
        \mathcal D\setminus C_0
    \right),
    \label{eq:sentence-retrieval}
\end{equation}
where $\operatorname{Concat}$ denotes ordered text concatenation under the backbone's tokenization and input-formatting convention.
A sentence receives a positive label if the retrieved set contains at least one missing gold document:
\begin{equation}
    y(q,s)
    =
    \mathbf 1\{C_{q,s}\cap M_q\ne\varnothing\}.
    \label{eq:sentence-label}
\end{equation}
This label records directly whether the question--sentence probe recovers any document in $M_q$ (rather than marginal improvement over querying with $q$ alone) and requires no additional sentence-level annotation.

\paragraph{Selector training and distillation.}
Scoring the sentence pool requires encoding multiple document windows at inference.
To limit this online cost, we train a BERT teacher \citep{devlin2019bert} offline and distill its sentence-scoring behavior into a smaller TinyBERT selector \citep{jiao2020tinybert}.
The teacher is trained on the sentence labels in Equation~\ref{eq:sentence-label} using class-weighted binary cross-entropy.
The teacher and the selector share the window format and the marker-based scoring of Section~\ref{sec:sentence-selection}.

Let $\mathbf a_q^T$ and $\mathbf a_q^S$ be their respective logits for all candidate sentences of question $q$.
The distillation objective is

\begin{equation}
    \mathcal L_{\mathrm{distill}}(q)
    =
    \operatorname{KL}\!\left(
        \operatorname{softmax}(\mathbf a_q^T)
        \,\Vert\,
        \operatorname{softmax}(\mathbf a_q^S)
    \right).
    \label{eq:selector-distillation}
\end{equation}
where normalization spans the entire sentence pool $\mathcal S_q$.
At inference, only the distilled selector runs; neither the teacher nor the retrieval probes are executed.

\paragraph{Calibrator training.}
With the selector fixed, calibrator training adjusts $\mathbf z_0$ so that the feedback query $\mathbf z$ ranks unretrieved gold documents $M_q$ above distracting non-gold documents, playing an analogous role to query-encoder contrastive training in dense retrieval \citep{karpukhin2020dense,yu2021improving} while updating only $F_\Delta$ and $\alpha$.
For each incomplete training question ($M_q\ne\varnothing$), every missing gold document $d^+\in M_q$ serves as a positive target.
We pair the question with a negative set $\mathcal N_q$ of non-gold distractors (non-gold documents from $C_0$, high-scoring false positives retrieved by $\mathbf z_0$ outside $C_0$, in-batch negatives, and random corpus documents) that excludes all documents in $G_q$ and their content-equivalent copies.

Writing $\rho_d=\operatorname{score}(\mathbf z,d)$, we optimize a multi-positive InfoNCE loss that contrasts each missing gold document $d^+\in M_q$ against $\mathcal N_q$ and averages across the $|M_q|$ missing targets:

\begin{equation}
\begin{aligned}
    p(d^+\mid q)
    &=
    \frac{\exp(\rho_{d^+}/\tau)}
    {\exp(\rho_{d^+}/\tau)
      +\sum_{d\in\mathcal N_q}\exp(\rho_d/\tau)},\\
    \mathcal L_{\mathrm{cal}}(q)
    &=
    -\frac{1}{|M_q|}
      \sum_{d^+\in M_q}\log p(d^+\mid q).
\end{aligned}
\label{eq:calibration-loss}
\end{equation}
where $\tau$ is a temperature hyperparameter.
Appendices~\ref{app:setup} and~\ref{app:attribution} give the training details.

\section{Experiments}
\label{sec:experiments}

\subsection{Experimental Setup}
\label{sec:exp-setup}

\paragraph{Datasets.}
We evaluate on three multi-hop datasets: HotpotQA \citep{yang2018hotpotqa}, 2WikiMultiHopQA \citep[2Wiki;][]{ho2020constructing}, and MuSiQue-Ans \citep[MuSiQue;][]{trivedi2022musique}.
Each benchmark requires two or more gold documents per question, provides document-level evidence annotations, and is standard across our multi-hop baselines \citep{trivedi2023interleaving,zhuang2024efficientrag,jin2025searchr1,chen2025research}.
All methods search the same sentence-indexed corpus for each dataset (509k, 385k, and 102k documents, respectively).
Because official test-set supporting-document labels are not publicly available, we follow prior work and evaluate on the official development sets (7,405, 12,576, and 2,417 questions, respectively). 
All model training and checkpoint selection strictly use gold-document-disjoint splits of the official training sets  (Appendix~\ref{app:setup}).

\paragraph{Compared systems.}
Each baseline uses the retriever from its original paper.
Dense feedback methods encode retrieved text into the query: ANCE-PRF \citep{yu2021improving} on ANCE \citep{xiong2020approximate} and ColBERT-PRF \citep{wang2021pseudo} on ColBERT \citep{khattab2020colbert}.
EfficientRAG \citep{zhuang2024efficientrag} on Contriever \citep{izacard2022unsupervised} builds its feedback query with a trained labeler and filter.
Three LLM agents interleave reasoning with retrieval: IRCoT \citep{trivedi2023interleaving} on BM25 \citep{robertson2009probabilistic}, and Search-R1 \citep{jin2025searchr1} and ReSearch \citep{chen2025research} on E5 \citep{wang2022text}.
LSFR uses BGE \citep{xiao2023cpack} as its frozen encoder $E$.
To test whether its gains depend on this backbone, we also run LSFR with MPNet \citep{song2020mpnet} and retrain the selector and calibrator.
Top-70 is our one-pass control: it retrieves 70 documents for the original question without feedback, as many candidates as each two-pass system collects.

\paragraph{Retrieval setting.}
To compare supplemental candidate discovery under a matched budget, each two-pass system retrieves $K_0 = 50$ initial and $K_1 = 20$ supplemental documents, yielding 70 candidates in $C=C_0\cup C_1$.
Both values are selected via preliminary study on HotpotQA and held fixed across all datasets and encoders.
Appendix~\ref{app:sensitivity} evaluates sensitivity to $K_0$, $K_1$, $K_{\mathrm{doc}}$, and $L$.
We first evaluate evidence completeness and then downstream reranking and answer generation (Section~\ref{sec:exp-downstream}).
ANCE-PRF and ColBERT-PRF build their feedback query from the top 3 documents of their own $C_0$, and EfficientRAG from the top 10.
We cap the LLM agents after two retrieval rounds to match the two-pass budget; Appendix~\ref{app:agents} reports runs under their native stopping policies.
Search-R1 and ReSearch write their own first query; every other system starts from the original question.
LSFR forms its sentence pool $\mathcal S_q$ from the top $K_{\mathrm{doc}}=16$ documents of $C_0$ and builds its feedback query from the $L=3$ highest-scoring sentences.

\paragraph{Metrics and reporting.}
Our primary metric is evidence completeness, $\mathrm{EM}@70$: the fraction of questions whose final candidate set $C$ contains a complete gold evidence set.
For questions with $M_q\ne\varnothing$, we also report missing-evidence recovery, $\mathrm{PR}@20=|M_q\cap C_1|/|M_q|$.
We measure full-request latency, from the question to $C$, on one NVIDIA L40S with batch size one.
Distance to optimum \citep[DTO;][]{marler2004survey,han2022balancing} combines both axes: it is the normalized distance from a system's completeness and log latency to the point with complete evidence and the lowest latency, averaged over the datasets.
We train LSFR, ANCE-PRF, and EfficientRAG with three seeds each and report means; the agents use their public checkpoints.
Appendix~\ref{app:setup} gives the timing protocol, the DTO normalization, and details on the statistical tests.

\subsection{Evidence Completeness and Efficiency}
\label{sec:exp-main}

\begin{table*}[t]
\centering
\small
\setlength{\tabcolsep}{4pt}
\newcolumntype{N}{>{\raggedleft\arraybackslash}p{4.1em}}
\begin{tabular}{llNNNNNNr}
\toprule
& & \multicolumn{3}{c}{Completeness ($\mathrm{EM}@70$, \%)} & \multicolumn{3}{c}{Latency (ms)} & \\
\cmidrule(lr){3-5}\cmidrule(lr){6-8}
System & Retriever & HotpotQA & 2Wiki & MuSiQue & HotpotQA & 2Wiki & MuSiQue & DTO$\downarrow$ \\
\midrule
\multicolumn{9}{l}{\emph{Dense feedback and multi-hop}} \\
ANCE-PRF          & ANCE       & 53.81 & 48.61 & 21.80 & 21.7 & 21.0 & 18.5 & 0.419 \\
ColBERT-PRF       & ColBERT    & 60.57 & 42.41 & 26.73 & 774.5 & 763.1 & 704.5 & 0.602 \\
EfficientRAG      & Contriever & 81.65 & 62.18 & \textbf{49.86} & 344.1 & 365.5 & 345.7 & 0.447 \\
\midrule
\multicolumn{9}{l}{\emph{LLM agents}} \\
IRCoT             & BM25       & 76.69 & 53.94 & 27.55 & 9031.9 & 8580.0 & 9261.2 & 0.793 \\
Search-R1         & E5         & \underline{84.58} & \underline{70.77} & \underline{46.13} & 2706.6 & 2446.6 & 2622.4 & 0.629 \\
ReSearch          & E5         & 77.16 & 68.06 & 41.70 & 3438.9 & 3397.7 & 3596.1 & 0.669 \\
\midrule
\multicolumn{9}{l}{\emph{LSFR and same-backbone controls}} \\
Top-70            & MPNet      & 44.04 & 27.51 & 20.52 & 16.2 & 13.4 & 9.3 & 0.490 \\
LSFR               & MPNet      & 60.35 & 46.82 & 29.90 & 41.4 & 37.8 & 27.8 & 0.403 \\
\addlinespace[3pt]
Top-70            & BGE        & 76.43 & 46.00 & 36.20 & 14.8 & 12.4 & 7.9 & \underline{0.333} \\
LSFR               & BGE        & \textbf{87.43} & \textbf{71.06} & 43.55 & 41.9 & 39.4 & 28.3 & \textbf{0.268} \\
\bottomrule
\end{tabular}
\caption{
Evidence completeness ($\mathrm{EM}@70$, \%), full-request latency (ms per question), and DTO (lower is better).
Each system uses its own retriever; LSFR and Top-70 share $C_0$ within each backbone.
Bold and underline mark the highest and second-highest completeness per dataset and the two lowest DTO.
}
\label{tab:main}
\end{table*}

\begin{figure}[!b]
\centering
\includegraphics[width=\columnwidth]{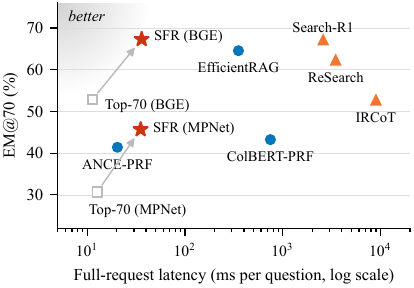}
\caption{
Evidence completeness against full-request latency, averaged over the three datasets (geometric mean for latency).
Up and left is better.
}
\label{fig:pareto}
\end{figure}

\paragraph{Same-backbone comparison.}
LSFR and Top-70 share $C_0$ and differ only in how they obtain the last 20 documents: LSFR searches with its feedback query, and Top-70 keeps the original question.
The feedback query finds gold documents that the original question does not (Table~\ref{tab:main}).
With BGE, LSFR raises $\mathrm{EM}@70$ by 7.4 to 25.1 points, with the largest gain on 2Wiki; with MPNet, it gains 9.4 to 19.3 points.
The second pass adds 20 to 27\,ms per question with BGE.
Appendix~\ref{app:controls} gives the same comparison for every retriever.

\paragraph{Cross-system comparison.}
Under the two-pass budget, LSFR (BGE) achieves the highest completeness on HotpotQA and 2Wiki without an online LLM, exceeding Search-R1 by 2.8 points on HotpotQA and matching it on 2Wiki, while EfficientRAG and Search-R1 remain ahead by 6.3 and 2.6 points on MuSiQue.  
Since each system uses its native retriever, cross-system totals reflect both first-pass encoder strength and supplemental feedback; Appendix~\ref{app:controls} separates the two by comparing each system against one-pass Top-70 on its own retriever.

\paragraph{Efficiency.}
LSFR (BGE) has the lowest DTO of the ten systems in Table~\ref{tab:main} (0.268).
Although Search-R1 achieves the second-highest completeness across all three datasets, its 2.4 to 2.7\,s per-query latency raises its DTO to 0.629.
The second pass lowers DTO on both backbones: from 0.333 for Top-70 to 0.268 for LSFR with BGE, and from 0.490 to 0.403 with MPNet.
No system in Figure~\ref{fig:pareto} is both faster and more complete on average.
Under the two-pass budget on HotpotQA and 2Wiki, LSFR (BGE) matches or exceeds the three agents in under 2\% of their latency. 
Under native multi-round stopping (Appendix~\ref{app:agents}), Search-R1 and ReSearch issue 2.6 to 3.2 searches per question to collect compact 6--13 document pools, achieving higher completeness on 2Wiki (83.5\% and 87.5\%) and higher downstream answer F1 at multi-second latency.
LSFR thus targets a distinct millisecond-scale two-pass operating point rather than replacing multi-round agentic search.

\subsection{Ablation Study}
\label{sec:exp-ablation}

\begin{table}[t]
\centering
\small
\setlength{\tabcolsep}{4pt}
\begin{tabular}{lrrr}
\toprule
 & HotpotQA & 2Wiki & MuSiQue \\
\midrule
Top-70                         & 76.43 & 46.00 & 36.20 \\
\midrule
\multicolumn{4}{l}{\emph{Selection / query rule, calibration off}} \\
Lead sentences                 & 80.03 & 54.68 & 39.55 \\
MMR                            & 80.38 & 55.14 & 40.67 \\
Cross-encoder                  & 84.21 & 62.96 & 42.41 \\
EfficientRAG constructor       & 85.80 & 63.69 & \textbf{48.90} \\
Selector (ours)                & \underline{86.20} & \underline{66.00} & 42.90 \\
\midrule
Full LSFR (selector + $F_\Delta$) & \textbf{87.43} & \textbf{71.06} & \underline{43.55} \\
\bottomrule
\end{tabular}
\caption{
Same-backbone second-pass controls and component ablations with BGE ($\mathrm{EM}@70$, \%).
All rows share $C_0$ and the second-pass budget ($K_1=20$).
Trained rows average three seeds; bold and underline mark the top two values per dataset.
}
\label{tab:ablation}
\end{table}

Table~\ref{tab:ablation} isolates feedback construction on a shared BGE first pass ($C_0$) and separates selection from calibration (details in Appendix~\ref{app:selection-controls}).

\paragraph{Sentence selection.}
We disable calibration and compare alternative feedback rules on the same BGE $C_0$ (Appendix~\ref{app:selection-controls}).
Taking the lead sentences of the top three documents or applying MMR \citep{carbonell1998use} gains 3 to 9 points over Top-70, showing that sentence feedback already helps without training.
Scoring the sentence pool with an off-the-shelf cross-encoder (\texttt{bge-reranker-base}) improves further to 84.21, 62.96, and 42.41.
Our distilled selector still leads the cross-encoder by 2.0 and 3.0 points on HotpotQA and 2Wiki, and outperforms an identical TinyBERT selector trained on gold supporting-fact annotations by 1.4 points on both datasets (Table~\ref{tab:contrasts}).
Question relevance and human answer-support labels are therefore weaker selection signals than our sentence labels, which directly mark sentences that retrieve a missing gold document (Equation~\ref{eq:sentence-label}).
EfficientRAG's query constructor reaches 48.90 $\mathrm{EM}@70$ on the same $C_0$, though the two tie in top-10 answer F1 after reranking (Appendix~\ref{app:downstream}).

\paragraph{Residual query calibration.}
With the selector and its feedback fixed, $F_\Delta$ adds 1.2, 5.1, and 0.6 points on HotpotQA, 2Wiki, and MuSiQue.
Selection thus accounts for most of the gain over Top-70, and calibration adds a smaller, consistent improvement.
Appendices~\ref{app:setup} and~\ref{app:attribution} report the fixed-selector calibration controls and analysis.

\subsection{Recovery by Initial Evidence State}
\label{sec:exp-states}

\begin{table}[t]
\centering
\small
\setlength{\tabcolsep}{4pt}
\resizebox{\columnwidth}{!}{%
\begin{tabular}{llrrrrrr}
\toprule
& & \multicolumn{2}{c}{HotpotQA} & \multicolumn{2}{c}{2Wiki} & \multicolumn{2}{c}{MuSiQue} \\
\cmidrule(lr){3-4}\cmidrule(lr){5-6}\cmidrule(lr){7-8}
& & Partial & Zero & Partial & Zero & Partial & Zero \\
\midrule
\multirow{2}{*}{BGE}
 & Top-70 & 10.9 & 7.7  & 3.2  & \textbf{14.3} & 8.6  & \textbf{6.7} \\
 & LSFR    & \textbf{54.4} & \textbf{15.3} & \textbf{56.4} & 12.8 & \textbf{21.8} & 5.5 \\
\midrule
\multirow{2}{*}{MPNet}
 & Top-70 & 6.5  & 7.3  & 4.5  & 6.5  & 5.8  & 8.1 \\
 & LSFR    & \textbf{39.3} & \textbf{20.6} & \textbf{35.5} & \textbf{39.7} & \textbf{20.9} & \textbf{16.8} \\
\midrule
\multicolumn{8}{l}{\emph{Number of questions in each state}} \\
\multicolumn{2}{l}{BGE}   & 1{,}866 & 84  & 6{,}928 & 56      & 1{,}500 & 137 \\
\multicolumn{2}{l}{MPNet} & 3{,}579 & 799 & 7{,}812 & 1{,}609 & 1{,}606 & 381 \\
\bottomrule
\end{tabular}}
\caption{
Missing-evidence recovery ($\mathrm{PR}@20$, \%), averaged separately over Partial and Zero questions.
Partial means $C_0$ contains some but not all gold documents ($M_q\ne\varnothing$ and $M_q\ne G_q$); Zero means it contains none ($M_q=G_q$).
Each backbone defines its own states through its retrieved $C_0$.
Bold marks the higher value within each Top-70/LSFR pair.
}
\label{tab:states}
\end{table}

LSFR builds its feedback from $C_0$, so its gain should depend on what $C_0$ already contains.
Table~\ref{tab:states} separates the partial state, where $C_0$ holds some gold documents, from the zero state, where it holds none.
In the partial state, LSFR recovers 21\% to 57\% of the missing documents, against 3\% to 11\% for Top-70.
This is the case LSFR targets, where a retrieved gold document can supply a sentence that leads to the missing one.
Partial-state questions also outnumber zero-state questions in every setting, so the gains in Table~\ref{tab:main} come mainly from them.
2Wiki has the most of them (6{,}928 of 12{,}576 questions with BGE) and the largest gain.

Zero-state recovery is mixed.
With MPNet, LSFR recovers two to six times the one-pass rate, as topically related non-gold passages still provide useful entity clues.
With BGE, first-pass search already leaves at most 137 harder zero-state questions per dataset, where LSFR exceeds Top-70 only on HotpotQA.

\subsection{Downstream Reranking and Answering}
\label{sec:exp-downstream}

\begin{table}[t]
\centering
\small
\setlength{\tabcolsep}{3pt}
\resizebox{\columnwidth}{!}{%
\begin{tabular}{lrrrrrr}
\toprule
& \multicolumn{2}{c}{HotpotQA} & \multicolumn{2}{c}{2Wiki} & \multicolumn{2}{c}{MuSiQue} \\
\cmidrule(lr){2-3}\cmidrule(lr){4-5}\cmidrule(lr){6-7}
& EM@10 & F1 & EM@10 & F1 & EM@10 & F1 \\
\midrule
Top-70 (BGE)        & 70.38 & 57.34 & 38.73 & 40.76 & 20.15 & 25.34 \\
LSFR (BGE)           & \textbf{77.74} & \underline{60.57} & \underline{46.32} & \underline{44.78} & 22.30 & \underline{26.53} \\
EfficientRAG        & 75.47 & 60.17 & 42.99 & 42.65 & \textbf{23.49} & \textbf{26.89} \\
Search-R1           & \underline{76.73} & \textbf{61.59} & \textbf{49.66} & \textbf{45.85} & \underline{22.59} & 25.18 \\
\bottomrule
\end{tabular}}
\caption{
Downstream $\mathrm{EM}@10$ (\%) and answer F1 (\%) under a shared frozen reranker and 7B reader. 
Bold and underline mark the top two values per column.
}
\label{tab:downstream}
\end{table}

Because downstream readers consume far fewer than 70 documents, we rerank each system's candidate pool with a frozen \texttt{bge-reranker-base} and generate answers from the top 10 documents using a frozen \texttt{Qwen2.5-7B-Instruct} reader (Table~\ref{tab:downstream}; full protocol and 10-system results in Appendix~\ref{app:downstream}).
Relative to Top-70 (BGE), LSFR raises top-10 evidence completeness ($\mathrm{EM}@10$) by 7.4, 7.6, and 2.2 points and answer F1 by 3.2, 4.0, and 1.2 points across HotpotQA, 2Wiki, and MuSiQue.
Across two-pass systems, downstream accuracy is mixed, as LSFR leads HotpotQA in $\mathrm{EM}@10$ and stays within 0.4 to 1.1 F1 points of the top baseline on every dataset.
Yet Table~\ref{tab:main} shows a huge latency gap: LSFR (BGE) finishes retrieval in 28--42\,ms per query versus 344--366\,ms for EfficientRAG (8--12$\times$ slower) and 2.4--2.7\,s for Search-R1 (62--93$\times$ slower), and its 20--27\,ms second pass adds under 10\% to end-to-end rerank-and-read latency (Appendix~\ref{app:downstream}).
Consistent with Section~\ref{sec:exp-states}, these F1 gains come from partial-state questions (+1.9 to +12.0 F1 over Top-70); when $C_0$ is already complete, adding $C_1$ slightly lowers top-10 completeness compared to reranking $C_0$ alone, though answer F1 remains on par with Top-70 (Appendix~\ref{app:downstream}).

\section{Conclusion and Future Work}
We presented Lightweight Selective Feedback Retrieval (LSFR), a lightweight two-pass framework that improves multi-document evidence completeness without online text generation or modifications to the base encoder and document index.
By supervising a distilled contextual selector with offline missing-evidence recovery labels and refining the resulting query through a small residual calibrator, LSFR consistently outperforms one-pass retrieval across three multi-hop benchmarks and two dense backbones.
Our analysis highlights two main findings.
First, training sentence selection on missing-evidence recovery outperforms heuristic selection based on question relevance and diversity, accounting for most of the overall gain while residual calibration provides a further boost.
Second, when first-pass retrieval captures partial gold evidence, selective sentence feedback recovers missing documents at millisecond-scale latency, matching or surpassing multi-second LLM search agents on two-hop benchmarks.

Future work will investigate lightweight adaptive stopping to skip the second pass when $C_0$ is already complete, and extend selective feedback to iterative multi-step recovery for deeper hop chains.

\section*{Limitations}
First, LSFR runs a supplemental search unconditionally on every query, incurring redundant computation and adding $K_1$ unnecessary distractor documents whenever $C_0$ already contains complete evidence.
Ideally, a dedicated classifier would skip the second pass on such queries, yet in preliminary experiments a learned gate struggled to detect missing hops reliably, whereas invoking a stronger external decision model would incur significant online latency, leaving lightweight adaptive stopping unresolved.
Second, a single supplemental pass cannot chain multiple missing intermediate hops at once and relies on original sentences in $C_0$, which limits gains on three- and four-hop questions.
Finally, retrieval-probe labels depend partly on the base encoder, adapting LSFR to a new dataset requires offline label generation and distillation, and sentence-level indexing increases memory usage over passage indexing.


\bibliography{custom}

\appendix
\section{Experimental Details}
\label{app:setup}

\paragraph{Corpora and splits.}
For each dataset we deduplicate all documents in the official question contexts into one corpus (509{,}115, 384{,}778, and 101{,}962 documents for HotpotQA, 2Wiki, and MuSiQue).
For BGE and MPNet we index every corpus at the sentence level (Section~\ref{sec:task-overview}); the HotpotQA corpus has 1{,}891{,}753 sentences.
We draw training and validation questions from the official training sets (45{,}219/5{,}024, 53{,}888/5{,}986, and 18{,}014/1{,}924 questions).
None of them shares a gold document, by identifier or by text, with the development questions.

\paragraph{Selector training.}
The teacher is \texttt{bert-base-uncased}, and the selector is the 4-layer, 312-dimensional TinyBERT.
Each trains for 5 epochs with an effective batch size of 16 windows, learning rates of $3\times10^{-5}$ for the encoder and $10^{-4}$ for the linear head, weight decay 0.01, and 10\% linear warm-up followed by linear decay.
The teacher fits the sentence labels (Equation~\ref{eq:sentence-label}), and the selector minimizes the distillation objective $\mathcal L_{\mathrm{distill}}$ (Equation~\ref{eq:selector-distillation}) at temperature 1.
We select both checkpoints by $\mathrm{PR}@20$ on the validation questions with $M_q\ne\varnothing$, with a feedback sequence of three sentences and no $F_\Delta$.

\paragraph{Calibrator training.}
We train the calibrator for 30 epochs with AdamW and a OneCycle schedule (peak learning rate $10^{-4}$, 10\% warm-up), an effective batch size of 64 questions, and $\tau=0.05$.
The negative set $\mathcal N_q$ has 48 documents: 16 non-gold documents of $C_0$, the 8 highest-scoring non-gold documents that $\mathbf z_0$ retrieves outside $C_0$, 16 in-batch negatives (missing gold documents of other questions in the batch), and 8 random corpus documents.
All multi-seed runs use random seeds 13, 42, and 87.
For full LSFR (Table~\ref{tab:main}), each seed trains a paired teacher, selector, and calibrator.

\paragraph{Compared systems.}
Table~\ref{tab:checkpoints} lists the base checkpoints and configurations for all systems.
For ColBERT-PRF, we cluster token embeddings of three feedback documents into 24 clusters and add ten expansion embeddings with weight 1.
EfficientRAG falls back to $q$ when its filter returns empty (about 15\% of HotpotQA queries).

\begin{table}[t]
\centering
\footnotesize
\setlength{\tabcolsep}{3pt}
\resizebox{\columnwidth}{!}{%
\begin{tabular}{ll}
\toprule
System / Backbone & Checkpoint / Implementation \\
\midrule
BGE / MPNet     & \nolinkurl{bge-base-en-v1.5} / \nolinkurl{all-mpnet-base-v2} \\
ANCE-PRF        & \nolinkurl{msmarco-roberta-base-ance-firstp} (3 seeds) \\
ColBERT-PRF     & \nolinkurl{colbert_model_checkpoint.zip} (PyTerrier) \\
EfficientRAG    & \nolinkurl{facebook/contriever-msmarco} + \nolinkurl{deberta-v3-large} \\
BM25 / IRCoT    & Elasticsearch 8.15.0 + \nolinkurl{google/flan-t5-xxl} (bf16) \\
E5 / Search-R1  & \nolinkurl{intfloat/e5-base-v2} + Qwen2.5-7B PPO (NQ+HPQA) \\
E5 / ReSearch   & \nolinkurl{intfloat/e5-base-v2} + Qwen2.5-7B-Instruct \\
\bottomrule
\end{tabular}}
\caption{Base checkpoints and implementations of compared systems.}
\label{tab:checkpoints}
\end{table}

\paragraph{Statistics.}
We assess pre-specified contrasts using a paired bootstrap over gold-document connected components (10{,}000 resamples, seed 42), keeping questions that share gold documents together in every resample.
We report Bonferroni-corrected 95\% confidence intervals for the pre-specified contrast families in Table~\ref{tab:contrasts}.

\paragraph{Timing and memory.}
We measure latency on one NVIDIA L40S with eight pinned CPU cores, after loading models and indexes, and each system handles one question at a time.
We time 200 questions per dataset after 20 warm-up questions, run each timing three times, and report the mean.
All dense indexes (sentence indexes for BGE and MPNet, document indexes for ANCE, Contriever, and E5, and ColBERT token embeddings) are served on GPU, and BM25 runs on CPU through a local Elasticsearch instance.
ColBERT-PRF uses its official IVFPQ index (100 partitions, depth 1{,}000) followed by exact scoring; all other dense retrievers run exact inner-product search.
Serving ANCE-PRF and EfficientRAG on GPU changes $\mathrm{EM}@70$ by at most 0.03 points against CPU evaluation.
Feedback construction, from the first-pass results to the feedback query and without index searches, takes 19 to 22\,ms for LSFR with BGE, 10\,ms for ANCE-PRF, 337 to 360\,ms for EfficientRAG, 533 to 569\,ms for ColBERT-PRF, and 1.3 to 9.2\,s for the three agents.
The second exact search of LSFR accounts for 1 to 8\,ms.
GPU memory peaks at 9.27\,GiB for LSFR (BGE) and 9.21\,GiB for Top-70 with BGE, both including the resident index; Search-R1 and ReSearch peak at 16.8 to 16.9\,GiB, and IRCoT at 44.2\,GiB.
Training all three BGE pipelines took about 24.4 GPU hours on the same hardware, of which teacher training took 18.6.

\paragraph{Distance to optimum.}
DTO is the distance to the utopia point of multi-objective optimization \citep{marler2004survey}, which \citet{han2022balancing} apply to two objectives.
For each dataset we normalize $\mathrm{EM}@70$ to $[0, 1]$ and min--max scale log latency across the systems in Table~\ref{tab:main}.
DTO is the Euclidean distance to $(1, 0)$, the point of 100\% completeness at the lowest observed latency, divided by $\sqrt{2}$ and averaged over the three datasets.
LSFR (BGE) keeps the lowest DTO when any one system is removed from the comparison (0.263 to 0.279) and under linear latency scaling (0.231, against 0.252 for EfficientRAG).

\section{One-Pass Control of Every Retriever}
\label{app:controls}

\begin{table*}[t]
\centering
\footnotesize
\setlength{\tabcolsep}{3pt}
\begin{tabular}{lrrrrrrrrr}
\toprule
& \multicolumn{3}{c}{HotpotQA} & \multicolumn{3}{c}{2Wiki} & \multicolumn{3}{c}{MuSiQue} \\
\cmidrule(lr){2-4}\cmidrule(lr){5-7}\cmidrule(lr){8-10}
System & $C_0$ & Top-70 & Two-pass & $C_0$ & Top-70 & Two-pass & $C_0$ & Top-70 & Two-pass \\
\midrule
ANCE / ANCE-PRF              & 30.55 & 32.80 & 53.81 (+21.00) & 25.70 & 27.77 & 48.61 (+20.84) & 14.77 & 16.92 & 21.80 (+4.88)  \\
ColBERT / ColBERT-PRF        & 57.18 & 59.99 & 60.57 (+0.58)  & 37.82 & 39.91 & 42.41 (+2.50)  & 22.51 & 25.24 & 26.73 (+1.49)  \\
Contriever / EfficientRAG    & 62.42 & 65.08 & 81.65 (+16.57) & 43.63 & 45.36 & 62.18 (+16.83) & 32.52 & 36.41 & 49.86 (+13.45) \\
BM25 / IRCoT                 & 63.28 & 66.35 & 76.69 (+10.34) & 35.81 & 36.85 & 53.94 (+17.09) & 17.67 & 20.40 & 27.55 (+7.16)  \\
E5 / Search-R1               & 55.21 & 74.88 & 84.58 (+9.70)  & 27.62 & 45.87 & 70.77 (+24.90) & 19.40 & 31.28 & 46.13 (+14.85) \\
E5 / ReSearch                & 20.65 & 74.88 & 77.16 (+2.28)  & 18.41 & 45.87 & 68.06 (+22.19) &  9.97 & 31.28 & 41.70 (+10.43) \\
MPNet / LSFR                 & 40.88 & 44.04 & 60.35 (+16.31) & 25.09 & 27.51 & 46.82 (+19.31) & 17.79 & 20.52 & 29.90 (+9.38)  \\
BGE / LSFR                   & 73.67 & 76.43 & 87.43 (+10.99) & 44.47 & 46.00 & 71.06 (+25.06) & 32.27 & 36.20 & 43.55 (+7.35)  \\
\bottomrule
\end{tabular}
\caption{
Evidence completeness (\%) of each system's $C_0$, and $\mathrm{EM}@70$ of Top-70 with the same retriever and of the two-pass system built on it.
Parentheses give the two-pass gain over Top-70.
}
\label{tab:controls}
\end{table*}

Table~\ref{tab:controls} compares each two-pass system with Top-70 on its own retriever.
Search-R1 and ReSearch write their own first query, so their $C_0$ differs from the first 50 documents of Top-70: on HotpotQA it is complete for 55.21\% and 20.65\% of the questions, against 74.88\% for Top-70.
Their gain over Top-70 therefore reflects two rounds of query writing.
For the other systems, $C_0$ is the first 50 documents of Top-70, and the gain measures the feedback step.

\section{Selection and Calibration Controls}
\label{app:attribution}
\label{app:selection-controls}

\paragraph{Selection rules.}
All selection rules in Table~\ref{tab:ablation} share $C_0$, the sentence pool $\mathcal S_q$, the input formatting, and the second-pass budget.
\emph{Lead sentences} takes the first sentence of each of the top three documents in $C_0$.
\emph{MMR} selects the sentence most similar to the question first, then iteratively adds two more unselected sentences maximizing $0.7\,\mathrm{sim}(q,s)-0.3\max_{j}\mathrm{sim}(s,s^{(j)})$.
\emph{Cross-encoder} scores each title-prefixed pool sentence against the question using frozen \texttt{bge-reranker-base} (zero-shot) and keeps the top three.
\emph{EfficientRAG constructor} applies our trained three-seed EfficientRAG labeler and filter to the top 10 documents of BGE $C_0$ and encodes the resulting query with BGE, falling back to $q$ on 7\% to 34\% of queries across datasets and seeds.
\emph{Supporting-fact selector} trains the identical TinyBERT architecture on the same incomplete training questions and pools using official sentence-level supporting-fact annotations on HotpotQA and 2Wiki as binary targets (omitted on MuSiQue, which lacks sentence-level annotations).

\begin{table*}[t]
\centering
\footnotesize
\setlength{\tabcolsep}{6pt}
\begin{tabular}{lccc}
\toprule
Contrast & HotpotQA & 2Wiki & MuSiQue \\
\midrule
Selector $-$ MMR                      & +5.82 [+4.43, +7.67]    & +10.86 [+9.33, +12.71]  & +2.23 [+0.53, +4.04] \\
Selector $-$ Cross-encoder            & +1.99 [+1.08, +3.31]    & +3.04 [+2.46, +3.72]    & +0.50 [$-$1.15, +2.17] \\
Selector $-$ Supporting-fact selector & +1.35 [+0.76, +2.15]    & +1.38 [+0.98, +1.80]    & -- \\
Selector $-$ EfficientRAG constructor & +0.40 [$-$0.21, +1.15]  & +2.31 [$-$3.28, +7.92]  & $-$6.00 [$-$8.41, $-$3.63] \\
\midrule
Calibrator positives $M_q$ $-$ $G_q$  & +0.06 [$-$0.24, +0.37]  & +0.13 [$-$0.21, +0.43]  & $-$0.14 [$-$0.77, +0.42] \\
\bottomrule
\end{tabular}
\caption{
Paired contrasts on $\mathrm{EM}@70$ with BGE.
The first four rows compare selection rules without $F_\Delta$; the last compares calibrator positives under one selector.
Intervals are Bonferroni-corrected, over six contrasts for the first and last rows and over five for the second and third.
}
\label{tab:contrasts}
\end{table*}

After Bonferroni correction, our selector outperforms MMR on all three datasets and outperforms both the cross-encoder and the supporting-fact selector on HotpotQA and 2Wiki (Table~\ref{tab:contrasts}); on MuSiQue, the selector and cross-encoder are statistically indistinguishable.
Against the EfficientRAG constructor, confidence intervals include zero on HotpotQA and 2Wiki (where the constructor exhibits high cross-seed variance; std 7.76 vs.\ 0.20 for our selector), while the constructor leads in $\mathrm{EM}@70$ on MuSiQue before converging to comparable top-10 answer F1 after reranking (Appendix~\ref{app:downstream}).
On partial-state questions, the uncalibrated selector recovers 49.5\%, 44.9\%, and 20.7\% of missing documents ($\mathrm{PR}@20$), compared to 26.5\%, 23.0\%, and 16.2\% for MMR.

\begin{table}[t]
\centering
\footnotesize
\setlength{\tabcolsep}{4pt}
\begin{tabular}{lrrr}
\toprule
& HotpotQA & 2Wiki & MuSiQue \\
\midrule
Selector, no $F_\Delta$         & 86.20 & 66.00 & 42.90 \\
\midrule
\multicolumn{4}{l}{\emph{One selector, three calibrator seeds}} \\
Positives $G_q$                 & 87.25 & 70.74 & 43.59 \\
Positives $M_q$                 & 87.31 & 70.87 & 43.46 \\
\midrule
\multicolumn{4}{l}{\emph{Paired selector and calibrator seeds}} \\
With $C_0'$, $\mathrm{EM}@12$   & 87.27 & 71.10 & 43.55 \\
LSFR                            & 87.43 & 71.06 & 43.55 \\
\bottomrule
\end{tabular}
\caption{
Calibrator training variants with BGE ($\mathrm{EM}@70$, \%, three seeds).
The middle rows vary calibrator positives under the fixed seed-42 selector (86.21, 66.13, and 42.99 without $F_\Delta$).
The $C_0'$ row adds counterfactual candidate sets (swapping one retrieved gold document in $C_0$ with a missing one on 20\% of incomplete queries) and selects checkpoints by validation $\mathrm{EM}@12$.
}
\label{tab:calibration}
\end{table}

\paragraph{Calibrator controls.}
Table~\ref{tab:calibration} shows that residual calibration is insensitive to supervision and selection details.
Using missing gold documents ($M_q$) versus all gold documents ($G_q$) as positives differs by at most 0.14 points, with all intervals including zero (Table~\ref{tab:contrasts}).
Similarly, counterfactual augmentation ($C_0'$) with $\mathrm{EM}@12$ checkpoint selection stays within 0.16 points of the simpler LSFR recipe across all datasets.
With MPNet, $F_\Delta$ yields consistent gains of 4.7, 8.9, and 0.7 points over the selector on HotpotQA, 2Wiki, and MuSiQue.

\section{Downstream Protocol and Results}
\label{app:downstream}

\paragraph{Protocol.}
The reranker is \texttt{bge-reranker-base} in FP16.
It scores each pair of the question and a candidate document (title and text, truncated on the document side to 512 tokens) once.
For a window of $K$ documents, we take the $K-2$ highest-scoring documents of $C_0$ and the two highest-scoring documents of $C_1$ and order them by reranker score; Top-70 treats the documents ranked 51 to 70 as $C_1$.
Supplemental documents then displace at most two documents of $C_0$ from the window.
The reader is \texttt{Qwen2.5-7B-Instruct} with greedy decoding and at most 64 new tokens.
Its prompt asks for a short answer and gives the first 200 words of each of the 10 documents in the window.
Answer EM and F1 follow SQuAD normalization and take the maximum over the gold answer and the MuSiQue aliases.
Multi-seed rows average their seeds per question.
Downstream evaluations of LSFR (BGE) in this appendix and Table~\ref{tab:native-f1} use the $C_0'$ candidate sets from Table~\ref{tab:calibration}, which differ from the final LSFR configuration by at most 0.16 $\mathrm{EM}@70$ points.

\begin{table*}[t]
\centering
\footnotesize
\setlength{\tabcolsep}{5pt}
\begin{tabular}{lrrrrrrrrr}
\toprule
& \multicolumn{3}{c}{HotpotQA} & \multicolumn{3}{c}{2Wiki} & \multicolumn{3}{c}{MuSiQue} \\
\cmidrule(lr){2-4}\cmidrule(lr){5-7}\cmidrule(lr){8-10}
System & EM@10 & A-EM & F1 & EM@10 & A-EM & F1 & EM@10 & A-EM & F1 \\
\midrule
\multicolumn{10}{l}{\emph{BGE first pass}} \\
First 50 documents          & 69.83 & 45.05 & 57.39 & 39.32 & 35.38 & 41.10 & 20.60 & 15.31 & 25.31 \\
Top-70                      & 70.38 & 45.12 & 57.34 & 38.73 & 35.15 & 40.76 & 20.15 & 14.94 & 25.34 \\
Cross-encoder               & 75.52 & 47.02 & 59.63 & 45.39 & 37.57 & 43.94 & 21.43 & 15.89 & 26.32 \\
Supporting-fact selector    & 76.50 & 47.54 & 60.18 & 46.43 & 38.17 & 44.55 & --    & --    & --    \\
EfficientRAG constructor    & 76.71 & 47.76 & 60.41 & 43.15 & 36.60 & 42.59 & 22.42 & 16.04 & 26.42 \\
LSFR                        & 77.74 & 47.86 & 60.57 & 46.32 & 38.34 & 44.78 & 22.30 & 15.93 & 26.53 \\
\midrule
\multicolumn{10}{l}{\emph{Other retrievers}} \\
Top-70 (MPNet)              & 42.59 & 37.93 & 49.17 & 23.45 & 30.09 & 35.43 & 13.12 & 14.11 & 23.85 \\
LSFR (MPNet)                & 55.81 & 42.19 & 53.90 & 34.69 & 33.15 & 38.88 & 16.99 & 15.40 & 25.59 \\
EfficientRAG                & 75.47 & 47.42 & 60.17 & 42.99 & 36.59 & 42.65 & 23.49 & 16.20 & 26.89 \\
Search-R1                   & 76.73 & 48.60 & 61.59 & 49.66 & 38.73 & 45.85 & 22.59 & 15.27 & 25.18 \\
\bottomrule
\end{tabular}
\caption{
Downstream results (\%): $\mathrm{EM}@10$ of the reading window, and answer EM (A-EM) and F1 of the reader on its 10 documents.
The first block shares the BGE $C_0$; its selection rules run without $F_\Delta$.
EfficientRAG and Search-R1 use the two-pass setting of Table~\ref{tab:main}.
}
\label{tab:downstream-full}
\end{table*}

\paragraph{Results.}
Table~\ref{tab:downstream-full} extends Table~\ref{tab:downstream} to every system we reranked.
With MPNet, LSFR improves on Top-70 by 13.2, 11.2, and 3.9 points of $\mathrm{EM}@10$ and by 4.7, 3.4, and 1.7 points of answer F1.
Among the rows that share the BGE $C_0$, LSFR is 0.9 to 2.2 points of $\mathrm{EM}@10$ and 0.2 to 0.9 F1 points above the cross-encoder.
It exceeds the supporting-fact selector on HotpotQA by 1.2 points of $\mathrm{EM}@10$ and 0.4 F1 points.
Against the EfficientRAG constructor, its gain on 2Wiki is 3.2 points of $\mathrm{EM}@10$ and 2.2 F1 points.

\begin{table}[t]
\centering
\footnotesize
\setlength{\tabcolsep}{3.5pt}
\begin{tabular}{llrc}
\toprule
Dataset & State & $n$ & F1 difference \\
\midrule
HotpotQA & Complete & 5{,}455 & +0.28 [$-$0.29, +0.76] \\
         & Partial  & 1{,}866 & +11.96 [+10.43, +13.78] \\
         & Zero     & 84      & +0.74 [$-$5.19, +5.12] \\
\midrule
2Wiki    & Complete & 5{,}592 & +0.70 [+0.13, +1.25] \\
         & Partial  & 6{,}928 & +6.74 [+5.99, +8.25] \\
         & Zero     & 56      & $-$1.48 [$-$5.90, +0.60] \\
\midrule
MuSiQue  & Complete & 780     & $-$0.15 [$-$2.04, +1.73] \\
         & Partial  & 1{,}500 & +1.94 [+0.80, +3.26] \\
         & Zero     & 137     & +0.64 [$-$1.62, +2.66] \\
\bottomrule
\end{tabular}
\caption{
Answer F1 of LSFR (BGE) minus that of Top-70, by the state of the BGE $C_0$.
Complete means $M_q=\varnothing$.
}
\label{tab:downstream-states}
\end{table}

\paragraph{By initial evidence state.}
Consistent with upstream recovery, answer-F1 gains originate from partial-state queries (Table~\ref{tab:downstream-states}): LSFR improves over Top-70 by 12.0, 6.7, and 1.9 F1 points on HotpotQA, 2Wiki, and MuSiQue, with all 95\% CIs excluding zero.
On already-complete queries, answer F1 remains on par with Top-70 (and +0.70 higher on 2Wiki); relative to reranking $C_0$ alone, reserving two window slots for $C_1$ lowers $\mathrm{EM}@10$ by 2.0, 3.0, and 5.9 points and reduces HotpotQA answer F1 by 0.8 points, underscoring the value of conditional second-pass skipping.
Broken down by official hop count on MuSiQue, $\mathrm{EM}@10$ / F1 gains over Top-70 concentrate on 2-hop queries (+3.3 / +2.2 across 1{,}252 queries) compared to 3-hop (+1.2 / +0.3 across 760) and 4-hop queries (+0.4 / $-$0.2 across 405).

\paragraph{Latency.}
From the question to the answer, Top-70 takes 276, 353, and 318\,ms on HotpotQA, 2Wiki, and MuSiQue: its retrieval time in Table~\ref{tab:main} plus reranking 70 documents and reading, measured on the 200 timing questions.
The second pass of LSFR adds 20 to 27\,ms (Table~\ref{tab:main}), less than 10\% of this time.

\section{Sentence Labels and Selector Transfer}
\label{app:labels}

\paragraph{Sentence labels.}
Positive sentence labels (Equation~\ref{eq:sentence-label}) are sparse.
On the training questions with $M_q\ne\varnothing$ and BGE, 8.9\%, 3.4\%, and 6.5\% of the pool sentences are positive on HotpotQA, 2Wiki, and MuSiQue, and 85\%, 87\%, and 64\% of the questions have at least one positive sentence.
A label depends on the encoder that runs the probe as well as on the sentence: on the question--sentence pairs that both encoders label, BGE and MPNet agree with Cohen's $\kappa$ of 0.34, 0.35, and 0.24.

\paragraph{Selected sentences.}
On partial-state validation questions with BGE, the selector takes 59\%, 80\%, and 50\% of its sentences from gold documents already in $C_0$, against 49\%, 67\%, and 45\% for the cross-encoder and 30\%, 33\%, and 26\% for MMR.
On HotpotQA and 2Wiki, 22\% and 30\% of its sentences contain every non-stopword of a missing gold document's title, the same shares as for the cross-encoder; on MuSiQue fewer than 9\% do under any rule.

\paragraph{Transfer between encoders.}
To assess cross-backbone portability, we apply each trained selector directly to the other encoder's $C_0$ and sentence pool without retraining or calibration.
The zero-shot transferred selector outperforms MMR in five of the six settings, retaining 53\% to 93\% of the native selector's gain over MMR while trailing the native selector by 0.2 to 3.9 points (on MuSiQue with MPNet, neither uncalibrated selector exceeds MMR).
Reusing an existing selector across encoders therefore preserves most of the selection benefit without repeating offline teacher training.

\begin{table}[t]
\centering
\footnotesize
\setlength{\tabcolsep}{5pt}
\begin{tabular}{lrrr}
\toprule
& \multicolumn{3}{c}{Target dataset} \\
\cmidrule(lr){2-4}
Trained on & HotpotQA & 2Wiki & MuSiQue \\
\midrule
MMR (no training) & 80.38 & 55.14 & 40.67 \\
\midrule
\multicolumn{4}{l}{\emph{Selector, no $F_\Delta$}} \\
HotpotQA & 86.20 & 62.94 & 42.97 \\
2Wiki    & 84.11 & 66.00 & 42.30 \\
MuSiQue  & 83.34 & 61.96 & 42.90 \\
\midrule
\multicolumn{4}{l}{\emph{Selector and $F_\Delta$}} \\
HotpotQA & 87.43 & 64.82 & 43.39 \\
2Wiki    & 84.47 & 71.06 & 42.63 \\
MuSiQue  & 83.60 & 62.07 & 43.55 \\
\bottomrule
\end{tabular}
\caption{
Selector transfer between datasets with BGE ($\mathrm{EM}@70$, \%, three seeds).
Each row applies models trained on one dataset to the $C_0$ and sentence pool of the target; the diagonal is the model trained on the target.
}
\label{tab:cross-dataset}
\end{table}

\paragraph{Transfer between datasets.}
Table~\ref{tab:cross-dataset} evaluates zero-shot transfer across datasets on the target's BGE index, $C_0$, and sentence pool.
Every transferred selector outperforms MMR; on HotpotQA and 2Wiki, it retains 51\% to 72\% of the native selector's gain over MMR (trailing the native selector by 2.1 to 4.0 points), and on MuSiQue, selectors trained on HotpotQA or 2Wiki match the native selector within 0.6 points.
Transferring the source calibrator alongside the selector still adds a small positive gain over the transferred selector alone in all six off-diagonal settings (+0.1 to +1.9 points), though the gain is smaller than that of a target-trained calibrator, widening the gap to the target-domain full model to 3.0 to 9.0 points on HotpotQA and 2Wiki.

\section{Hyperparameter and Budget Sensitivity}
\label{app:sensitivity}

\begin{table*}[t]
\centering
\footnotesize
\setlength{\tabcolsep}{5pt}
\begin{tabular}{lrrrrrrrrrr}
\toprule
& \multicolumn{3}{c}{$L$, with $F_\Delta$} & \multicolumn{3}{c}{$L$, no $F_\Delta$} & \multicolumn{4}{c}{$K_{\mathrm{doc}}$, no $F_\Delta$} \\
\cmidrule(lr){2-4}\cmidrule(lr){5-7}\cmidrule(lr){8-11}
Dataset & 1 & 2 & 3 & 1 & 2 & 3 & 8 & 16 & 32 & 50 \\
\midrule
HotpotQA & 88.48 & 87.94 & 86.74 & 87.78 & 86.43 & 85.07 & 84.77 & 85.07 & 85.29 & 85.27 \\
2Wiki    & 95.01 & 94.95 & 94.52 & 93.75 & 92.85 & 92.01 & 92.10 & 92.01 & 92.05 & 92.06 \\
MuSiQue  & 48.44 & 47.45 & 47.45 & 47.30 & 45.84 & 46.57 & 46.15 & 46.57 & 46.15 & 45.95 \\
\bottomrule
\end{tabular}
\caption{
$\mathrm{EM}@70$ (\%) on validation questions when one setting varies (BGE, seed-42 selector).
LSFR uses $L=3$ and $K_{\mathrm{doc}}=16$.
Each $L$ with $F_\Delta$ has its own calibrator.
}
\label{tab:sensitivity}
\end{table*}

\begin{table}[t]
\centering
\footnotesize
\setlength{\tabcolsep}{3.5pt}
\resizebox{\columnwidth}{!}{%
\begin{tabular}{llrrrrrr}
\toprule
& $(K_0,K_1)$ & (50,5) & (50,10) & (50,20) & (50,40) & (20,20) & (100,20) \\
\midrule
HotpotQA & LSFR     & 83.72 & 85.73 & 87.43 & 89.03 & 83.95 & 89.99 \\
         & One pass & 74.46 & 75.18 & 76.43 & 78.28 & 71.87 & 80.39 \\
         & Depth    & 203 & 285 & 365 & 496 & 214 & $>$540 \\
\midrule
2Wiki    & LSFR     & 64.67 & 68.01 & 71.06 & 73.69 & 69.31 & 72.26 \\
         & One pass & 44.90 & 45.28 & 46.00 & 47.11 & 43.39 & 48.53 \\
         & Depth    & $>$540 & $>$540 & $>$540 & $>$540 & $>$540 & $>$540 \\
\midrule
MuSiQue  & LSFR     & 39.26 & 41.07 & 43.55 & 47.10 & 36.16 & 49.69 \\
         & One pass & 33.31 & 34.38 & 36.20 & 38.39 & 29.83 & 41.54 \\
         & Depth    & 99 & 117 & 143 & 193 & 70 & 262 \\
\bottomrule
\end{tabular}}
\caption{
Budget sensitivity on the development sets (BGE, three seeds).
LSFR and One pass give the evidence completeness (\%) of $C$ and of one-pass retrieval with the same number of documents.
Depth is the number of documents one-pass retrieval needs to reach the completeness of LSFR.
}
\label{tab:budget}
\end{table}

\paragraph{Feedback sentences and pool depth.}
Table~\ref{tab:sensitivity} varies $L$ and $K_{\mathrm{doc}}$ on the held-out validation splits (where first-pass retrieval on 2Wiki is easier than on the development set: 80.8\% vs.\ 46.0\% for Top-70).
Adding $F_\Delta$ yields consistent gains (+0.7 to +2.5 points) at every $L \in \{1, 2, 3\}$.
Although $L=1$ scores 0.5 to 1.7 points higher than $L=3$ on these validation splits, we retain the fixed $L=3$ configuration uniformly across datasets rather than tuning $L$ per benchmark, as all settings remain robust and incur nearly identical latency.
Varying pool depth $K_{\mathrm{doc}}$ from 8 to 50 changes $\mathrm{EM}@70$ by at most 0.6 points, whereas feedback construction takes 2.0 to 2.2 times longer at $K_{\mathrm{doc}}=50$ than at $K_{\mathrm{doc}}=16$, supporting $K_{\mathrm{doc}}=16$ as an efficient operating point.

\paragraph{Budget.}
Table~\ref{tab:budget} varies $(K_0, K_1)$ on the development sets.
Every two-pass split improves over matched-budget one-pass retrieval by 6.0 to 26.6 points, including when applying the $K_0=50$-trained selector to different initial depths ($K_0=20$ or $100$).
To match LSFR's completeness at 70 documents, one-pass retrieval requires 365 documents on HotpotQA, 143 on MuSiQue, and over 540 on 2Wiki (more than $5\times$ the candidate pool on two-hop benchmarks).
Alternative 70-document splits such as $(40,30)$ remain within 0.6 points of $(50,20)$ on validation queries, showing low sensitivity to the exact allocation.

\section{LLM Agents Under Native Stopping Policies}
\label{app:agents}

\begin{table}[t]
\centering
\footnotesize
\setlength{\tabcolsep}{4pt}
\resizebox{\columnwidth}{!}{%
\begin{tabular}{llrrrr}
\toprule
Agent & Dataset & Native & Docs & Searches & Two-pass \\
\midrule
Search-R1 & HotpotQA & 74.0 &  5.8 & 2.65 & 84.5 \\
          & 2Wiki    & 83.5 &  7.4 & 3.10 & 71.0 \\
          & MuSiQue  & 43.5 &  7.4 & 3.21 & 46.5 \\
\midrule
ReSearch  & HotpotQA & 69.5 & 10.4 & 2.59 & 73.0 \\
          & 2Wiki    & 87.5 & 12.7 & 3.14 & 69.0 \\
          & MuSiQue  & 43.0 & 12.6 & 3.22 & 38.0 \\
\midrule
IRCoT     & HotpotQA & 54.0 & 13.2 & 7.02 & 78.0 \\
          & 2Wiki    & 51.5 & 13.3 & 7.32 & 57.0 \\
          & MuSiQue  & 15.0 & 14.7 & 6.20 & 24.0 \\
\bottomrule
\end{tabular}}
\caption{
Native stopping policies on the 200 timing questions per dataset.
Native is the evidence completeness (\%) of the documents a run keeps under its own stopping policy, capped at eight searches, and Two-pass is the $\mathrm{EM}@70$ under the setting of Table~\ref{tab:main}.
Docs and Searches are means per question.
}
\label{tab:native}
\end{table}

We run Search-R1, ReSearch, and IRCoT under their native stopping policies, capped at eight searches, on the 200 timing questions per dataset (Table~\ref{tab:native}).
Search-R1 and ReSearch run about three searches per question and keep 6 to 13 documents.
On 2Wiki these documents are complete for 83.5\% and 87.5\% of the questions, against 71.0\% and 69.0\% in the two-pass setting; ReSearch also gains on MuSiQue, and the two-pass setting is more complete in the other cases.
Search-R1 and ReSearch hit the cap on at most 4.5\% of the questions.
IRCoT hits it on 68\% to 88\%, so its native completeness is a lower bound.

\begin{table}[t]
\centering
\footnotesize
\setlength{\tabcolsep}{4pt}
\begin{tabular}{lrrr}
\toprule
& HotpotQA & 2Wiki & MuSiQue \\
\midrule
Top-70 (BGE)             & 57.84 & 40.29 & 22.57 \\
LSFR (BGE)               & 59.51 & 45.61 & 25.18 \\
Search-R1, two-pass      & 65.99 & 47.36 & 23.35 \\
Search-R1, native        & 65.38 & 59.74 & 38.64 \\
ReSearch, native         & 66.60 & 59.46 & 39.25 \\
\bottomrule
\end{tabular}
\caption{
Answer F1 (\%) of the reader of Appendix~\ref{app:downstream} on the 200 timing questions per dataset.
Native rows rerank the documents an agent kept under its own stopping policy and read the top 10.
}
\label{tab:native-f1}
\end{table}

Table~\ref{tab:native-f1} evaluates the shared reader of Appendix~\ref{app:downstream} on each native agent's collected documents.
Native Search-R1 and ReSearch achieve 5.9 to 14.1 higher answer F1 than LSFR (BGE) across the three datasets, at the cost of 4.8 to 8.8\,s per question before reranking and reading, over an order of magnitude slower than LSFR's end-to-end latency (under 0.4\,s including reranking and reading).

\end{document}